\documentclass[letterpaper,twocolumn,10pt]{article}
\usepackage{usenix2019_v3}

\usepackage{graphicx}
\usepackage{xspace}
\usepackage{enumitem}
\usepackage{subcaption}
\usepackage{booktabs}
\usepackage{amsmath}

\newif\ifanonymous
\anonymousfalse  %

\newif\ifnotes
\notesfalse      %

\newcommand{\sys}{{Tandem}\xspace}
\newcommand{\sysfirst}{\textit{\textbf{Tandem}}\xspace}

\makeatletter
\renewcommand\paragraph{\@startsection{paragraph}{4}{\z@}%
  {0.5ex \@plus 0.2ex \@minus 0.2ex}{-0.5em}{\normalfont\normalsize\bfseries\itshape}}
\makeatother

\makeatletter
\renewcommand\subsection{\@startsection{subsection}{2}{\z@}%
  {-2.0ex \@plus -0.4ex \@minus -0.2ex}{1.0ex \@plus 0.2ex}{\normalfont\large\bfseries}}
\g@addto@macro\normalsize{%
  \setlength\abovedisplayskip{4pt \@plus 2pt \@minus 2pt}%
  \setlength\belowdisplayskip{4pt \@plus 2pt \@minus 2pt}%
  \setlength\abovedisplayshortskip{2pt \@plus 1pt}%
  \setlength\belowdisplayshortskip{2pt \@plus 1pt}}
\makeatother
\setlist{itemsep=1pt, parsep=0pt, topsep=2pt}
\makeatletter
\renewcommand{\footnoterule}{\kern -3\p@ \hrule \@width \columnwidth \kern 2.6\p@}
\makeatother

\begin{document}

\date{}

\title{\Large \bf \sysfirst: Keeping Every Agent Program Fast with Program-Aware KV Reuse}

\ifanonymous
\author{{\rm Anonymous Author(s)}}
\else
\author{
{\rm Karthik Namboori, Agrim Bari, Dhruv Deshmukh, Anjaly Parayil, Ankur Mallick,}\\
{\rm Sam Jacobs, Spyros Mastorakis, Renee St.\ Amant, Victor R\"uhle, Saravan Rajmohan}\\
Microsoft M365 Research
}
\fi

\maketitle

\begingroup
\renewcommand{\thefootnote}{}
\makeatletter
\renewcommand{\@makefntext}[1]{\noindent #1}
\makeatother
\footnotetext{For code access, contact \href{mailto:t-knamboori@microsoft.com}{t-knamboori@microsoft.com}.}
\endgroup

\begin{abstract}
Agents built on large language models (LLMs)
complete tasks through sequences of LLM requests
interleaved with tool calls, which we call
programs. Since users wait for entire programs,
service providers seek to keep program completion
times low while offering differentiated service
through service classes, such as Premium and
Standard, with different latency objectives.
However, at high concurrency, growing program
contexts compete for GPU memory, and independent
routing, scheduling, and caching decisions can
repeatedly delay some programs, even when overall
key--value (KV) cache reuse is high.

We present \sys, an agent-serving system that
coordinates these decisions to reduce maximum
program completion time while supporting
differentiated service. Its router and instance
schedulers share an ordering rule based on
uncached prompt length divided by service-class
weight. This rule lets the router anticipate
scheduling decisions when placing programs while
giving Premium requests precedence without strict
priority. To limit memory contention and preserve
reusable KV across instances, \sys controls
program admission and uses program state to manage
a shared write-back CPU KV pool. Across two coding-agent traces and two LLMs, at
high load, \sys reduces maximum
program completion time and the age of the oldest
unfinished program by factors of 1.8--4.9 and
1.7--7.7, respectively, while completing 3--65\%
more programs than the best baseline for each metric.

\end{abstract}

\section{Introduction}
\label{sec:intro}

\paragraph{Agents are a growing inference workload.}
Large language models (LLMs) increasingly power agents that use tools
to complete tasks such as searching for information and writing code.
In October 2026, API keys classified as agentic accounted for 76\%
of OpenRouter's tokens, up from 8\% a year earlier~\cite{openrouterOct2026}.
An agent sends one LLM request after another without waiting for human
input, and each request can trigger a tool call whose output becomes
part of the next request~\cite{yao2023react}. We call a model request,
together with any tool call it triggers, a \emph{step}, and the
sequence of steps that completes a task a \emph{program}.

\begin{figure}[t]
  \centering
  \IfFileExists{figures/pdf/headline_llama_beyondswe_6h.pdf}{%
    \includegraphics[width=\columnwidth]{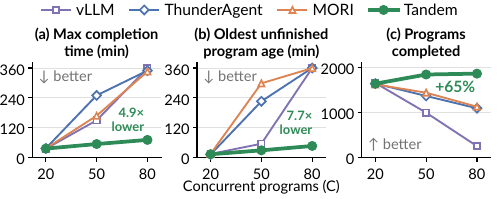}%
  }{%
    \fbox{\parbox[c][1.3in][c]{0.95\columnwidth}{\centering
      Placeholder: figures/pdf/headline\_llama\_beyondswe.pdf}}%
  }
  \caption{\sys against prior agent-serving systems as the number of
    concurrent programs $C$ grows (Llama-3.1-8B, BeyondSWE, two H100 GPUs, 6 hour runs).
    Left: maximum program completion time. Middle:
    Age of the oldest unfinished program (lower is better). Right: Programs completed (higher is
    better). Bold labels: change at $C=80$ relative to the best baseline.}
  \label{fig:headline}
\end{figure}

\paragraph{The slowest program matters.}
Since users wait for the entire program, service
providers seek to keep program completion times
low. However, a system may sustain high throughput
while repeatedly delaying some programs, whose
long completion times are obscured by averages.
We therefore focus on reducing the
\emph{maximum program completion time}.
Providers may also offer service classes, such as
Premium and Standard, to accommodate different
latency requirements or offer different service-level
objectives to paying users. We seek to provide
differentiated service by finishing Premium
programs sooner without excessively delaying
Standard ones. Neither objective should come at
the cost of completing fewer programs.

\paragraph{Each serving decision affects later steps.}
Successive requests of a program share much of
their context, making key--value (KV) cache reuse
important for avoiding recomputation. However,
as programs progress, their contexts grow:
one SWE-bench Pro program reaches 92,500 tokens,
requiring 12.1~GB of KV with Llama-3.1-8B
(Figure~\ref{fig:context-kv-program-growth}).
At high concurrency, preserving this KV requires
deciding \emph{where} requests run (routing),
\emph{when} they run (scheduling), and
\emph{what} KV is retained (caching).
These decisions are interdependent: a request
that waits too long may lose its cached KV,
increasing the work required to serve it and
potentially delaying other requests. Similarly,
moving a program may make its previously cached
KV inaccessible. Existing systems~\cite{vllm,thunderagent,mori}
do not fully account for these interactions,
allowing such delays to accumulate over
a program's lifetime
(\S\ref{sec:observations}).

\paragraph{High KV reuse is not enough.}
Although KV reuse reduces the work required to
serve programs, it does not determine which
programs make progress. For example, at 80 concurrent programs, 
MORI~\cite{mori} and 
ThunderAgent~\cite{thunderagent} reuse KV for 92--95\% and
88--93\% of prompt tokens, yet in every setting at least one program that started 
at the beginning of the six-hour run is still unfinished when the run ends. 
Both generally resume paused programs only when their
contexts fit in an instance's available GPU memory,
so programs with long contexts can be repeatedly
passed over (\S\ref{sec:eval-latency}).

\paragraph{Queue order determines opportunities for KV reuse.}
A request can arrive with most of its prompt
cached but lose that KV while waiting behind
other requests that allocate new KV. Thus,
unlike conventional scheduling problems, the
work required to serve a request can increase
while it waits. We call the number of prompt
tokens whose KV is not on the GPU the
\emph{uncached prompt length}. Serving requests
with a small uncached prompt length first seeks
to exploit opportunities for KV reuse before
they are lost. However, this ordering ignores
service classes, whereas strict Premium
priority may delay Standard programs excessively
and miss opportunities for KV reuse. Scheduling
should therefore account for both uncached
prompt length and service class.

\paragraph{The router must anticipate queue order.}
Once instances reorder their queues, an instance
with more queued work may serve an incoming
request sooner than one with less queued work.
What matters is the work that will run
\emph{ahead} of the request, which depends on
its uncached prompt length and service class.
Routing must therefore account for how instances
order their requests. However, choosing an
instance where a program can resume sooner may
make its cached KV inaccessible if it remains
on the original GPU or in a private CPU
tier~\cite{thunderagent,mori}. Routing must
therefore be coordinated with both instance
scheduling and KV management.

\paragraph{Our approach.}
We present \sys{}, an agent-serving system that
coordinates routing, scheduling and KV management
to reduce maximum program completion time while
supporting differentiated service. Its router
and instance schedulers share an ordering rule:
requests with the smallest uncached prompt
length divided by service-class weight run
first~\cite{smith1956wspt}.
\emph{Prefill Reservations} let the router
anticipate this ordering when choosing an
instance. To give already-started programs
opportunities to finish, \sys controls program
admission and avoids unnecessary pauses. A
shared write-back CPU KV pool complements these
decisions by preserving reusable KV across
instances, using program state to determine
which KV to retain. Together, these mechanisms let \sys reduce
the work required to serve programs and
control how that work is distributed across
them. Figure~\ref{fig:headline} illustrates
the benefits of this coordination. As
concurrency increases, existing systems
complete fewer programs while their maximum
completion times approach the experiment
duration. In contrast, at 80 concurrent
programs, \sys reduces maximum program
completion time and the age of the oldest
unfinished program by factors of 4.9 and 7.7,
respectively, while completing 65\% more
programs than the best baseline for each
metric.

\paragraph{Contributions.}
\begin{itemize}[leftmargin=*,
    itemsep=2pt plus 1pt, parsep=0pt,
    topsep=2pt plus 1pt]
  \item A characterization of how routing,
        scheduling and caching decisions affect
        KV reuse and repeatedly delay some
        agent programs
        (\S\ref{sec:observations}).
  \item A co-designed router and instance
        scheduler that share an ordering rule
        balancing KV reuse with differentiated
        service. Prefill Reservations let the
        router anticipate instance scheduling
        decisions (\S\ref{sec:design:sched}).
  \item Program-aware KV management that
        coordinates admission, pauses and KV
        retention, and preserves reusable KV
        across instances through a shared
        write-back CPU pool. The pool writes
        1.1--6.8$\times$ less KV to CPU memory
        than the baselines' CPU tiers
        (\S\ref{sec:design:sched},
        \S\ref{sec:design:pool},
        \S\ref{sec:eval-overheads}).
  \item An implementation on ThunderAgent and
        vLLM~\cite{thunderagent,vllm}
        (\S\ref{sec:impl}). At 80 concurrent
        programs, \sys reduces maximum program
        completion time by a factor of 1.8--4.9
        and completes 1.03--1.65$\times$ as many
        programs as the best-performing baseline
        among vLLM, ThunderAgent and
        MORI~\cite{mori}. In a separate 180-minute experiment, compared to
equal weights, 4:1 service-class weights reduce maximum Premium program completion time by 13\% while increasing that of Standard programs by 21\% (\S\ref{sec:eval-differentiated-service}).
\end{itemize}

\section{Background}
\label{sec:background}

\subsection{Agent Programs}
\label{sec:bg-agents}

\begin{figure}[t]
  \centering
  \includegraphics[
  page=1,
  width=\columnwidth
]{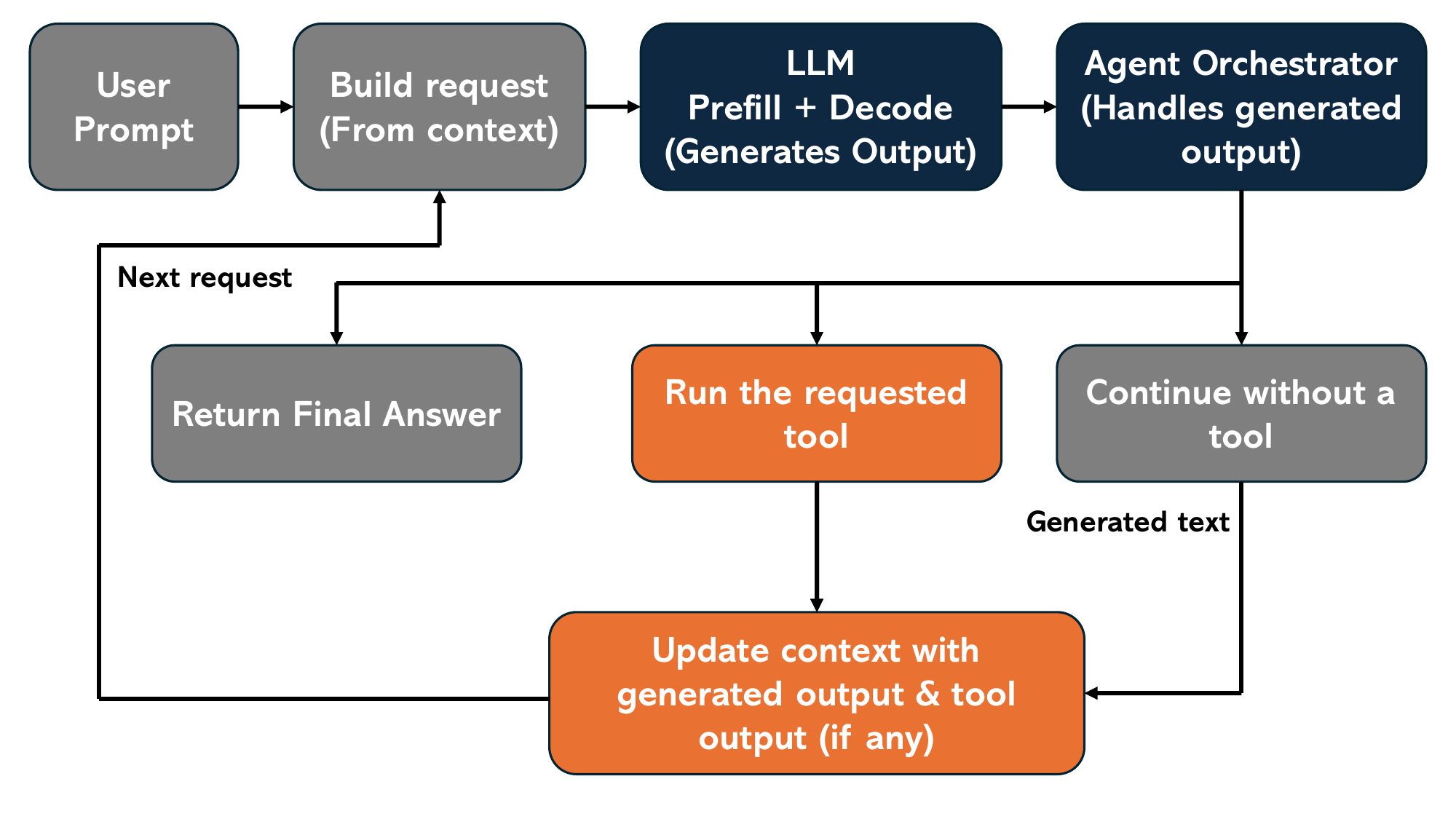}
  \caption{Decode generates the output. The agent orchestrator uses it and the agent’s rules to return a final answer, run a tool, or continue with another request.}
  \label{fig:agentic-loop}
\end{figure}

\begin{figure}[t]
  \centering
  \includegraphics[width=\columnwidth]{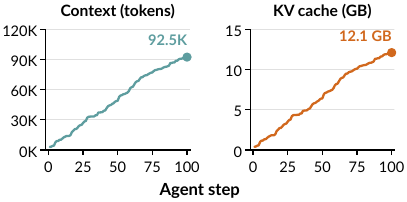}
  \caption{Context (left) and KV cache (right) of one SWE-bench Pro program,
    served with Llama-3.1-8B, over its 100 steps.}
  \label{fig:context-kv-program-growth}
\end{figure}

Each step of a program consists of a model request and any tool call it
triggers. Based on the generated output, the agent orchestrator runs a
tool, continues without one, or returns a final answer
(Figure~\ref{fig:agentic-loop}). A program's context, and with it its
KV cache, typically grows with every step. Figure~\ref{fig:context-kv-program-growth}
shows a 100-step SWE-bench Pro program whose context grows from 2,900
to 92,500 tokens. With Llama-3.1-8B, which uses 128~KiB of KV per token,
its last step needs 12.1~GB. While a program runs a tool, it sends no
requests, but its KV still occupies GPU memory. Keeping the KV saves
work when the program returns but leaves less memory for other
programs. Evicting it, however, means reloading or recomputing it later.

\subsection{LLM Inference and the KV Cache}
\label{sec:bg-kv}

\paragraph{Prefix caching and eviction in vLLM.}
When a program sends its next request, the model can reuse the KV of
the previous prompt and response and only the new tool output must be
prefilled. vLLM~\cite{vllm} stores KV in fixed-size blocks, each
identified by a hash of its tokens and its predecessor's hash, so a
request reuses the longest run of cached blocks from the start of its
prompt (Figure~\ref{fig:prefix-cache-reuse}). Blocks that no running
request uses enter a free queue in least recently used (LRU) order and
stay reusable until vLLM reclaims them from its front. vLLM enqueues a
request's freed blocks starting from the end of its context, so blocks
near the start of a context stay cached longest, and the program that
has been in a tool call longest loses its KV first, from the end
(Figure~\ref{fig:prefix-cache-evict}).

\paragraph{CPU tiers.}
Some systems also keep KV in CPU memory, which we call a \emph{CPU
tier}, and load it back instead of recomputing it. A
\emph{write-through} tier copies each block when it is computed, even
while the GPU still holds it. A \emph{write-back} tier copies a block
only when the GPU evicts it.

\begin{figure*}[t]
  \centering
  \begin{subfigure}[b]{0.45\textwidth}
    \centering
      \includegraphics[
          page=2,
          trim={20mm 40mm 20mm 15mm},
          clip,
          width=\columnwidth
        ]{figures/pdf/Paper-Diagrams.pdf}
    \caption{Prefix caching: request $k{+}1$ reuses the blocks it shares with
      request $k$ and prefills only the rest.}
    \label{fig:prefix-cache-reuse}
  \end{subfigure}\hfill
  \begin{subfigure}[b]{0.51\textwidth}
    \centering
      \includegraphics[
          page=3,
          trim={20mm 40mm 15mm 15mm},
          clip,
          width=\columnwidth
        ]{figures/pdf/Paper-Diagrams.pdf}
    \caption{Eviction: freed blocks are reused from the head of an LRU queue,
      so the program longest in a tool call loses its cache first, from the
      end of its context.}
    \label{fig:prefix-cache-evict}
  \end{subfigure}
  \caption{Prefix caching and eviction in vLLM.}
  \label{fig:prefix-cache}
\end{figure*}

\subsection{Serving Programs on Many Instances}
\label{sec:bg-multi}

\paragraph{Routing.}
A router chooses one of several model instances for each request. A
\emph{least-loaded} policy picks the instance with the most available
capacity, which may not cache the request's prefix. A \emph{cache-aware}
policy picks the instance with the longest cached prefix, which may be
busy. Systems such as Preble and Dynamo weigh both~\cite{preble,dynamo}.

\paragraph{Program-level scheduling in ThunderAgent.}
\sys builds on ThunderAgent~\cite{thunderagent},
which extends vLLM with program-level scheduling
to manage GPU memory contention across programs.
We describe its scheduling mechanisms here to
establish the basis for our design.

ThunderAgent assigns each new program to an
instance with sufficient capacity, preferring
the one with the fewest active tokens. A program
is \emph{active} while assigned to an instance,
\emph{reasoning} while a request is in flight,
and \emph{acting} between requests. Requests
of active programs return to their assigned
instances. ThunderAgent estimates KV demand
from program context lengths, discounting an
acting program's demand by $2^{-t}$, where $t$
is the time in seconds since its tool call began.

When demand exceeds capacity, ThunderAgent
pauses acting programs first and, if needed,
marks reasoning programs to pause when their
current requests finish. New and paused programs
wait at the router. When memory becomes available,
the router selects programs to resume, smallest
context first, and places them, largest first,
on instances with the most free KV memory,
regardless of where their KV is cached. A program
that resumes on a different instance
\emph{migrates}. A 30-minute resume timeout
provides protection against prolonged waits.

\sys retains this program-level scheduling
structure but revisits how programs are
admitted, ordered, placed and paused, and
coordinates these decisions with KV management
(\S\ref{sec:design:sched},
\S\ref{sec:design:pool}).

\section{Where Programs Lose Their KV Cache}
\label{sec:observations}

\begin{figure}[t]
  \centering
  \includegraphics[page=4,trim={10mm 0mm 10mm 0mm},clip,width=\columnwidth]{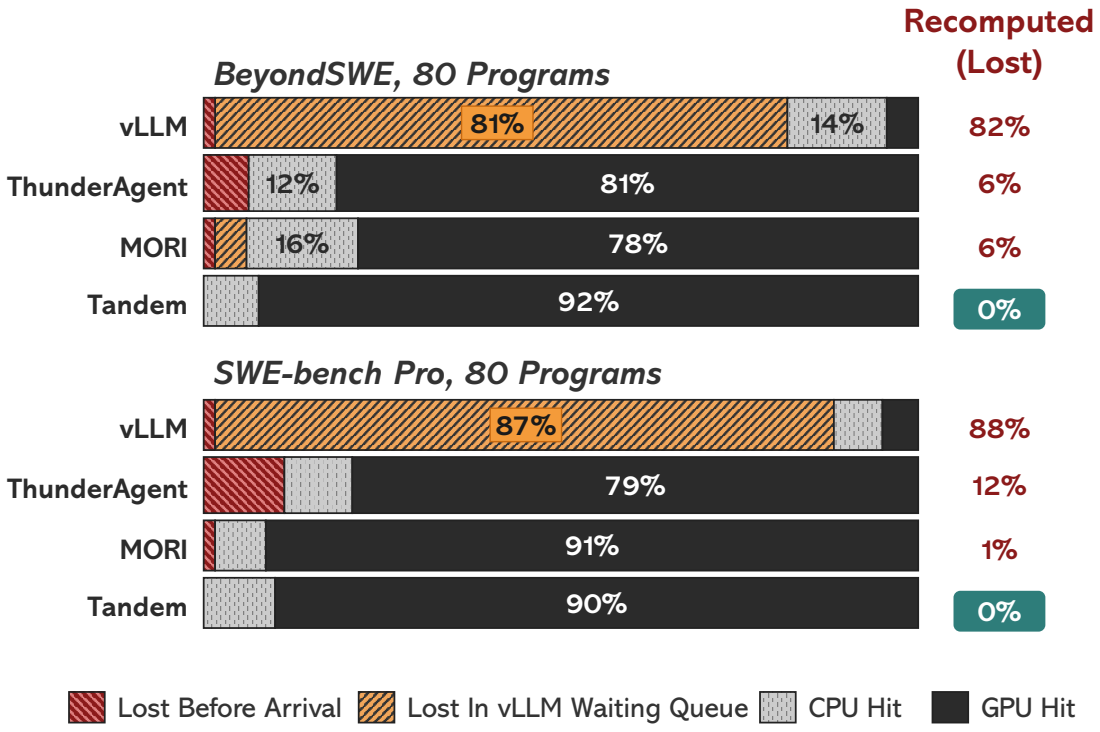}
  \caption{Where the KV for a step's reusable context is found when the request runs, at 80 concurrent programs (Llama-3.1-8B, 2x H100s). For each category in the legend, we sum its associated tokens over all requests in a run and divide by the total reusable context across steps in the run. Recomputed KV cache is the sum of KV lost before arrival and KV lost while waiting in vLLM's queue.}
  \label{fig:obs-kv-source}
\end{figure}

\paragraph{Measuring cache loss.}
A program's next request usually includes the prompt and response of
its previous request. We call these tokens its \emph{reusable context}.
For each request, we record how much of its reusable context has KV on
its instance's GPU or in CPU memory when the request arrives at the
instance, using the router's index of the blocks that each instance
and CPU tier report as stored or removed. When vLLM schedules the
request, we record how much KV it actually reuses or loads. We count CPU-resident 
KV only for the blocks that directly follow the GPU-cached prefix, because 
vLLM requires only these blocks to maintain the prefix chain. A request arrives 
at an instance when the router 
forwards it, after any hold at the router. For vLLM (which does not hold requests at the router), 
this is when the request reaches the router. The
difference separates KV lost before the request arrived from KV lost
while it waited in the instance's waiting queue. Requests that waited less than 50~ms 
lost at most 1.5\% of the KV that the index reported. We analyze the runs of
\S\ref{sec:eval} at 50 and 80 concurrent programs on two H100 GPUs.
Each baseline instance has a private 120~GiB CPU tier (write-through
for vLLM and ThunderAgent, write-back for MORI), and \sys shares
240~GiB across both instances. Figure~\ref{fig:obs-kv-source} shows
Llama-3.1-8B at 80 programs.

\paragraph{Lesson 1: Queue order affects the work
required to serve requests.}
With CPU offloading, vLLM recomputes KV for 82\%
of the reusable context on BeyondSWE and 88\%
on SWE-bench Pro, although almost all of this
KV (81 and 87 percentage points) was cached
when the request arrived
(Figure~\ref{fig:obs-kv-source}).
ThunderAgent recomputes 6--12\%, MORI 1--6\%,
and \sys almost none. In a first-come,
first-served queue, requests with large
uncached prompts can allocate new KV and
evict the cached prefixes of waiting requests,
increasing their prefill work. Across multiple
steps, a program can repeatedly incur this
cost. Serving requests with little uncached work first seeks
to preserve opportunities for KV reuse and thereby
greedily reduce recomputation
(\S\ref{sec:design:sched}).

\paragraph{Lesson 2: CPU caching can waste
capacity and restrict program placement.}
A write-through tier copies every block when
it is computed, including blocks the GPU
still holds. At 80 programs, each of vLLM's
120~GiB tiers is overwritten every 79--83~s
with Llama-3.1-8B and supplies only 7--14\%
of the reusable context. Programs that wait
longer risk losing even their CPU-resident KV.
MORI's write-back tier avoids unnecessary
copies but remains private to each instance.
MORI resumes almost all programs on the
instance holding their KV, while those that
migrate recompute nearly all of their reusable
context. CPU caching should therefore preserve
KV without restricting where programs resume,
motivating a shared write-back pool
(\S\ref{sec:design:pool}).

\paragraph{Lesson 3: Pausing a program can
increase the cost of resuming it.}
In ThunderAgent at 80 programs, the first
requests after a resume account for only
15--25\% of reusable-context tokens but over
99\% of the tokens whose KV it recomputes.
Migration contributes to this recomputation.
At 50 and 80 programs, 32--44\% of resumed
programs moved to another instance. Their
original instance could still serve 75--83\%
of their context from GPU or CPU memory,
compared to only 20--27\% at the destination.
Thus, repeatedly pausing a program can delay
it both while it waits to resume and through
additional prefill after resumption. Moreover,
in \sys runs using ThunderAgent's marking
rule at 80 programs, up to 94\% of pause
marks were no longer needed when the marked
request finished. These observations motivate
avoiding unnecessary pauses
(\S\ref{sec:design:sched}) and preserving KV
across migrations (\S\ref{sec:migration}).

\paragraph{Lesson 4: Recency alone does not
identify which KV to retain.}
When a program finishes or its orchestrator
rewrites its context, for example through
compaction, some KV blocks are no longer
referenced by any unfinished program. We
call them \emph{dead}. In our runs, 4--10\%
of the blocks evicted from GPU memory were
already dead. A recency-based policy cannot
distinguish these blocks from those that
unfinished programs may reuse. The program
state available at the router can therefore
guide which blocks to offload and which to
evict first (\S\ref{sec:design:pool}).

Together, these lessons show that KV reuse depends on
when requests run, where programs resume, and which
programs may reuse the cached KV. Addressing these
problems requires coordinating routing, scheduling and
KV management rather than optimizing them independently.

\section{Design}
\label{sec:design}
\begin{figure*}[t]
  \centering
  \includegraphics[page=5,width=\textwidth]{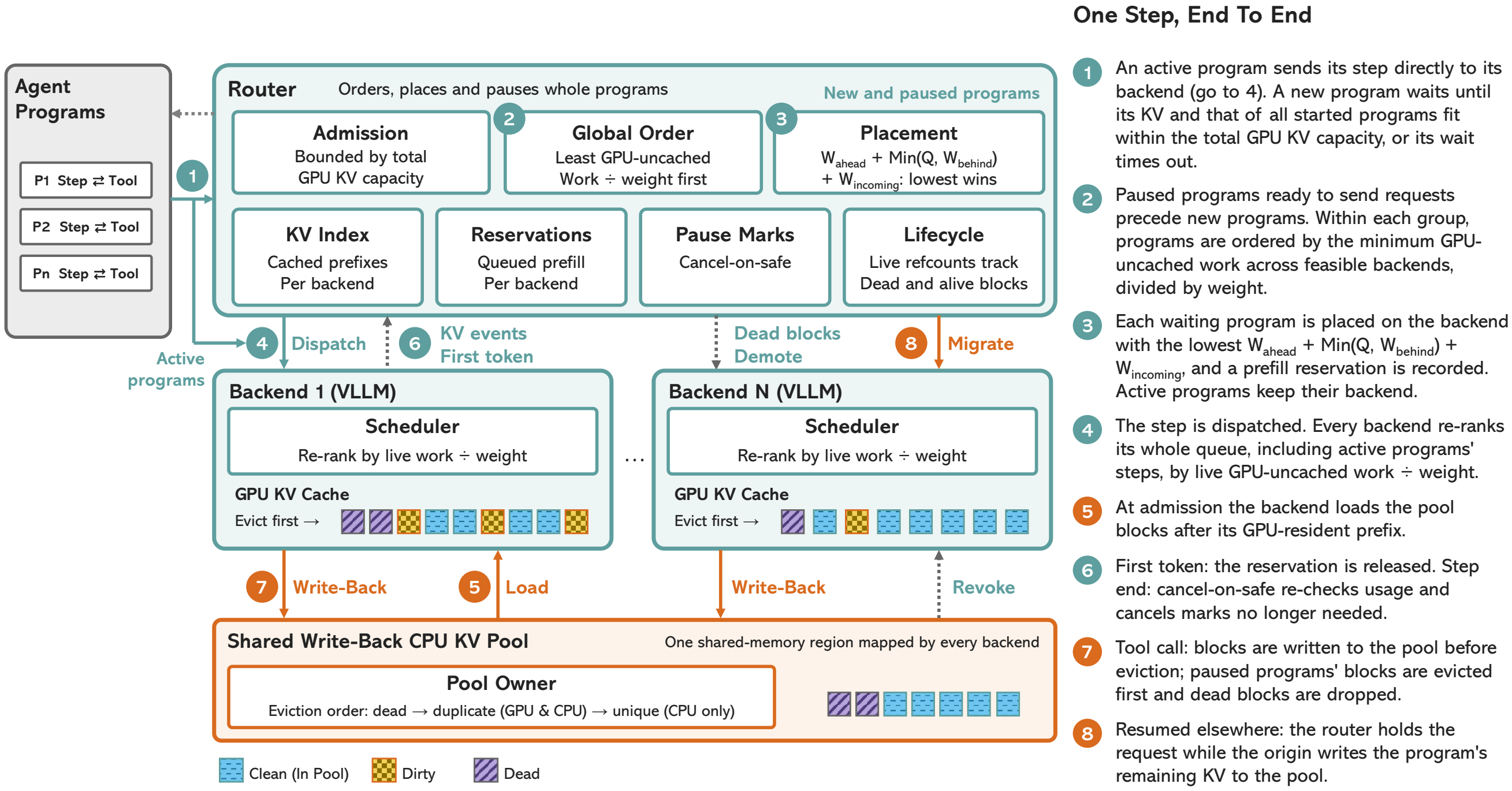}
  \caption{Architecture of \sys{}. The numbered actions show how a
    request is routed and served, and how its KV may be cached or
    moved. Blue denotes steps involving the router while orange denotes steps by 
    the CPU pool. An active program sends each step directly to the instance that served its previous step. The router orders and places programs only when they start or resume after a
     pause, and every instance orders its own queue by uncached work, whichever path a step took.}
  \label{fig:architecture}
\end{figure*}

Figure~\ref{fig:architecture} shows the design
of \sys. To reduce maximum program completion
time, \sys seeks to preserve reusable KV while
avoiding repeated delays to individual programs.
Its router and instance schedulers coordinate
where and when requests run, accounting for
their service classes
(\S\ref{sec:design:sched}). A shared CPU KV
pool complements these decisions by preserving
reusable KV across pauses and migrations
(\S\ref{sec:design:pool}).

\subsection{Scheduling and Routing}
\label{sec:design:sched}

\sys builds on ThunderAgent's program-level scheduling
(\S\ref{sec:bg-multi}). It changes how requests are ordered, where
paused programs resume, when new programs start and when programs
pause.

\paragraph{One ordering rule.}
As Lesson~1 shows (\S\ref{sec:observations}),
the work required to serve a request can
increase while it waits. We therefore seek
to serve requests with opportunities for KV
reuse before these opportunities are lost.
A request's \emph{uncached prompt length} on
an instance is the number of its prompt
tokens whose KV is not on that instance's
GPU. Although loading KV from CPU memory is
cheaper than recomputing it, both require
additional work compared to GPU-resident KV.
The router and instance schedulers use this
common measure of work.

To account for differentiated service, each
program has a service-class weight. Among
requests eligible for scheduling, we serve
those with the smallest uncached prompt
length divided by their weight first,
breaking ties by arrival order. With 4:1
weights, a Standard request can run ahead of
a Premium request if its uncached prompt
length is less than a quarter of the Premium
request's. This allows preferential service
without disregarding opportunities for KV
reuse in Standard programs. We use 4:1 by
default and evaluate other weights in
\S\ref{sec:eval-differentiated-service}.
Before each scheduling iteration, an instance
reorders its queue using the KV currently on
its GPU, which may have changed since the
router placed the requests.

\paragraph{Anticipating instance order.}
When the router resumes a paused program, it
can place it on any instance with sufficient
GPU memory. Least-loaded and cache-aware
routing (\S\ref{sec:bg-multi}) consider
instance load and KV availability separately.
However, even policies that account for
both~\cite{preble,dynamo} can make poor
placement decisions when instances reorder
their queues. The delay an incoming request
experiences depends not on the total queued
work but on the work scheduled ahead of it.
The router must therefore anticipate each
instance's scheduling decisions when
estimating this delay. The router therefore keeps a
\emph{Prefill Reservation} for every request that it has sent, or is
about to send, to an instance and that has not yet produced its first
token. A reservation records the instance, the request's uncached
prompt length on that instance, and its program's weight. The router
creates it when it places a program, before the program sends its
request, so later placements in the same round already see it, and
removes it at the first token or when the request ends. For each
candidate instance $b$, the router inserts the incoming request among
$b$'s reservations by the ordering rule and computes
\[
  \mathit{score}(b) =
    W_{\mathrm{ahead}}(b)
    + \min\bigl(Q, W_{\mathrm{behind}}(b)\bigr)
    + W_{\mathrm{incoming}}(b).
\]
The weights thus decide which reservations are ahead of the request
and which are behind it. $W_{\mathrm{ahead}}$ and $W_{\mathrm{behind}}$
then sum the unweighted uncached prompt lengths of these reservations,
because weights change the order of the work but not its amount, and
$W_{\mathrm{incoming}}$ is the request's own uncached prompt length
on $b$. Although requests ranked behind the incoming
request should not delay it in the predicted
order, some of their prefill may already be
running and cannot be interrupted. We account
for this by including up to one iteration's
token budget $Q$ of their uncached work.
The score thus accounts for both the work
that may delay the incoming request and its
own GPU-uncached work on the instance. The router picks the lowest score,
breaking ties in favor of the instance whose GPU caches the longest
prefix of the request. For example, assume all requests have equal
service-class weights. Consider an incoming
request with an uncached prompt length of 2K
tokens and $Q=4$K. Instance $A$ has four
queued requests of 1.5K tokens each, and instance $B$ has one of 12K.
$B$ has twice as many queued tokens, but all four requests on $A$ run
first, so $A$ scores $6\text{K} + 0 + 2\text{K} = 8$K. On $B$, the 12K
request runs after the new one, so $B$ scores
$0 + 4\text{K} + 2\text{K} = 6$K, and the router chooses $B$.

\paragraph{Admitting and resuming programs.}
Every 5~s, the router tries to start or resume the programs that wait
at it. It considers paused programs that are ready to send their next
request first and new programs second. It ranks the programs in each
group by the ordering rule described above. A request's uncached
prompt length depends on the instance, because each GPU caches
different KV. For ranking, the router computes it on every instance
with enough free memory and uses the smallest result. For example, consider two requests with equal
service-class weights. Request $X$ has a
50K-token prompt of which instance $A$ caches
45K tokens, while request $Y$ has a 20K-token
prompt that no instance caches.
$X$ ranks first (5K vs.\ 20K uncached tokens)
despite its longer prompt, allowing the router
to exploit its opportunity for KV reuse.
This ranking determines which program to place
first, not where to place it. The router may
still place $X$ on another instance if the
reduction in preceding work outweighs its
additional GPU-uncached work, as determined
by the Prefill Reservation score. Paused programs that are
still running a tool come last, smallest context first, and resume only
if memory remains.

Admitting too many programs can increase
waiting at individual instances, restrict
placement choices for returning programs,
and cause already-started programs to pause.
To limit this contention, \sys uses an
\emph{admission gate}: unless its wait times
out, a new program starts only if its KV
demand and that of all started programs,
including paused ones, fit within the total
GPU KV capacity. The gate estimates
demand from current context lengths without
discounting programs in tool calls. This
favors completing already-started programs
while retaining flexibility in program
placement. Unlike the admission gate, which counts every
started program in full, the router uses
ThunderAgent's discounted KV demand estimate
(\S\ref{sec:bg-multi}) when determining
whether an instance has room for a resumed
program. Programs with requests in flight
count in full, while paused programs belong
to no instance and hence do not count.

\paragraph{Bounding waits at the router.}
A program that has waited at the router for 30 minutes, including at
the admission gate, starts or resumes without a memory check. A
returning program resumes on its last instance, and a new program
starts on the instance running the fewest programs. This bounds each
wait at the router, not a program's completion time.

\paragraph{Cancel-On-Safe.}
As contexts grow, an instance's programs may need more KV than its GPU
holds, and \sys pauses programs as ThunderAgent does
(\S\ref{sec:bg-multi}). A program with a request in flight is only
marked, and it pauses when the request finishes. By then, other
programs may have finished or paused. \sys therefore rechecks the
instance whenever a request finishes, a program ends or programs are
paused, and it clears the instance's pause marks once its programs fit
again. This check, which we call \emph{Cancel-On-Safe}, avoids
interruptions that would cost a resume and possibly a migration
(\S\ref{sec:observations}, Lesson~3). We evaluate it in \S\ref{sec:eval-components-ablation}.

\subsection{A Shared Write-Back KV Pool}
\label{sec:design:pool}

Prefill Reservations give the router
flexibility in choosing where a program
resumes, but realizing this flexibility
requires preserving reusable KV across
instances. Unlike MORI's private write-back
tiers (\S\ref{sec:observations}), \sys shares
a CPU KV pool across all instances on a
machine. Furthermore, the program state
maintained by the router guides which KV
the pool retains, favoring blocks that
unfinished programs may reuse rather than
relying solely on recency.

\paragraph{One pool for all instances.}
All instances on a machine map one pool in CPU memory, and any
instance can load a block that another one wrote~\cite{mooncake,lmcache,llmd}. A \emph{pool owner}
process indexes blocks by vLLM's prefix hash, which all instances
compute with the same seed (\S\ref{sec:bg-kv}), and tracks which
instances also hold a GPU copy of each block. A prefix shared by
programs on several instances is therefore stored once. Because the
pool is write-back, an instance writes a block only when the block
nears GPU eviction and an unfinished program still references it, so
the KV of programs that finish while it is on the GPU costs no writes.

\paragraph{Evicting GPU blocks by program state.}
\sys keeps vLLM's LRU free queue (\S\ref{sec:bg-kv}) but uses signals
from the router to change which blocks reach its front. The router
counts the unfinished programs that reference each block in their
current prompts. When the count reaches zero, because a program
finished or its context was rewritten, the router tells the instances
and the pool owner that the block is dead (\S\ref{sec:observations}, Lesson~4). Instances evict
dead blocks first and discard them without writing them to the pool.
When a program pauses, the router asks its instance to \emph{demote}
the program's free blocks toward the front of the queue, except blocks
that another running program references. Demoted blocks are written
to the pool before they are evicted. Both signals are only hints, and
a dead block that a later prompt matches becomes live again.

\paragraph{Writing ahead of eviction.}
A GPU block is \emph{clean} if the pool already holds a copy and
\emph{dirty} otherwise. An instance cannot reuse a block's GPU memory
until its write finishes, so at every scheduling iteration it writes a
few live dirty blocks near the front of the queue in the background.
In our runs with at least 50 concurrent programs, 68--92\% of the
evicted blocks were already clean.

\paragraph{Evicting pool blocks.}
To free a slot, the pool owner removes the oldest block among dead
blocks first, then among blocks that also have a GPU copy, and only
then among blocks held only in the pool. Before it removes a copy, it
asks every instance with a clean GPU copy of the block to mark that
copy dirty, so no instance relies on a copy the pool no longer holds.

\paragraph{Loading a cached prefix.}
Before running a request, an instance loads from the pool the
consecutive blocks that follow its GPU-cached prefix, and the pool
owner pins them until the copy finishes. Because vLLM evicts the end of
a context first, the first missing block is the last one to leave the
GPU, and its write may still be in flight when the program's next
request arrives. The instance then delays the request for up to four
scheduling iterations ($\approx$150~ms with Llama-3.1-8B) before it
recomputes what it cannot load. We use four iterations as a middle 
ground. A shorter wait would often give up before the write finishes 
and recompute blocks that are already in the pool, whereas a longer 
wait would delay the request and risk evicting the rest of its prefix 
from the GPU while it waits.

\paragraph{Reusing KV after migration.}
\label{sec:migration}
When a paused program resumes on another instance, some of its
reusable blocks may still be only on the original GPU. The router holds
the program's next request, asks the original instance to write those
blocks to the pool, and dispatches the request when the writes finish
or after 10~s. The new instance then loads the prefix from the pool.
By reducing the recomputation associated with
migration, the shared pool allows the router
to better exploit placement opportunities
identified by Prefill Reservations
(\S\ref{sec:design:sched}).
We report migration statistics in \S\ref{sec:eval-overheads}.

\section{Implementation}
\label{sec:impl}
Our implementation of \sys adds about 5,500 lines of Python to
ThunderAgent~\cite{thunderagent} and vLLM~0.27.1~\cite{vllm}. We developed the research ideas and system design
ourselves and used Claude Opus 5.5 to assist with
implementation under our supervision.
The router builds an index of each instance's GPU blocks from vLLM's KV
events and hashes prompts as vLLM does, which gives it each instance's
cached prefix for a request. On the vLLM side, each instance reorders
its waiting queue before a scheduling iteration when at least two
requests wait. We extend vLLM's \texttt{OffloadingConnector} with the
write-back policy and reuse its GPU--CPU copy path. Our extension
starts writes before eviction and ensures that each required write
finishes before vLLM reuses the GPU memory. The shared pool is a file
in \texttt{/dev/shm} that every instance on a machine maps. Feature
flags turn each mechanism on or off for our ablations.

\section{Evaluation}
\label{sec:eval}

We evaluate \sys on two models and two agent traces at three levels of
concurrency against vLLM, ThunderAgent and MORI to answer four
questions.
\begin{enumerate}[leftmargin=*, itemsep=1pt, topsep=2pt]
    \item How much does \sys reduce the maximum program completion time? (\S\ref{sec:eval-latency})
    \item Can \sys finish Premium programs sooner than Standard ones, and at what cost? (\S\ref{sec:eval-differentiated-service})
    \item Does \sys achieve this without completing fewer programs or wasting capacity? (\S\ref{sec:eval-throughput})
    \item How does each mechanism contribute, and what does it cost at runtime? (\S\ref{sec:eval-components-ablation})
\end{enumerate}

\subsection{Experimental Setup}
\label{sec:eval-setup}

\paragraph{Models and environment.}
We use Llama-3.1-8B-Instruct~\cite{llama3}, which we call
Llama-3.1-8B, and the mixture-of-experts model
Qwen3-30B-A3B~\cite{qwen3}, both with a context length of 131K tokens
(through YaRN~\cite{peng2024yarn} for Qwen3-30B-A3B), and run one
instance per GPU. \S\ref{sec:eval-latency}--\S\ref{sec:eval-throughput}
use two NVIDIA H100 NVL GPUs (94~GB each), and \S\ref{sec:eval-components-ablation}
uses four NVIDIA A100 PCIe GPUs (80~GB each). All systems have the same CPU KV cache budget
when offloading is enabled. Each baseline
instance has a private 120~GiB CPU tier,
whereas \sys shares the same total capacity
(240 and 480~GiB) across instances. On
machines with non-uniform memory access (NUMA), each instance writes
only to the part of the pool on its own NUMA node, as a baseline
instance does with its private tier, but reads from any part.

\begin{figure}[t]
  \centering
  \includegraphics[width=\columnwidth]{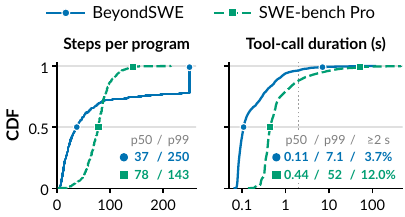}
  \caption{Steps per program and tool-call duration for BeyondSWE and SWE-bench Pro. BeyondSWE programs stop at
mini-SWE-agent's 250-step limit, which 22\% of them reach.}
  \label{fig:trace}
\end{figure}

\paragraph{Workloads.}
We replay two traces (Figure~\ref{fig:trace}).
BeyondSWE~\cite{chen2026beyondswe} was recorded with
mini-SWE-agent~\cite{yang2024sweagent} running Llama-3.1-8B, and
SWE-bench Pro comes from public SWE-agent trajectories of Claude
Sonnet 4.5~\cite{scaleai_swebenchpro_traces}. A trace records each
program's initial prompt and, for each step, the output length, the
tool output and the tool-call duration. The median tool call lasts
0.11~s in BeyondSWE and 0.44~s in SWE-bench Pro, but calls of at least
2~s account for 63\% and 87\% of tool time. Our driver keeps $C$
programs in the system. Each of $C$ workers sends a program's next
request with the recorded output length, appends the generated text so
that the next prompt starts with the cached prefix, sleeps for the
recorded tool-call duration and appends the tool output. When a program
finishes, the worker starts the next one. All runs use the same program
order and $C=20$, 50 and 80. Metrics count only the steps and programs
that finish within the measurement window:
180 minutes for the weight sweep
(\S\ref{sec:eval-differentiated-service})
and 360 minutes otherwise. After the window, no new
programs start, and running programs get up to 15 more minutes to
finish. The same 40\% of programs are Premium in every run, chosen once 
with a fixed seed. Baselines and runs with equal weights carry these 
labels only for analysis. When the driver reaches the end of a trace, 
it starts again from the first program under a new program identifier, 
and a repeated program keeps its service class.

\paragraph{Baselines.}
vLLM~\cite{vllm} runs behind a proxy that keeps each program on the
instance that had the fewest programs when it started.
ThunderAgent~\cite{thunderagent} uses the
program-level scheduling policy described
in \S\ref{sec:bg-multi}. MORI~\cite{mori}
builds on ThunderAgent. Every 5~s, it ranks programs by idleness, the
share of time spent in tool calls over the last five steps, keeps the
least idle programs on the GPU and offloads the KV of the most idle
ones. All baselines offload KV to a CPU tier, which is write-through
for vLLM and ThunderAgent and write-back for MORI. We use the
open-source ThunderAgent and MORI. \sys marks 40\% of the programs as Premium. In \S\ref{sec:eval-latency} and \S\ref{sec:eval-throughput}, it weighs both classes equally (1:1), \S\ref{sec:eval-components-ablation} uses 4:1 Premium:Standard weights, and \S\ref{sec:eval-differentiated-service} compares weights.

\paragraph{Metrics.}
Program completion time includes the entire
duration from the arrival of the first
request at the router to program completion,
including waiting for admission. We report
the \emph{maximum program completion time}
across completed programs, both overall and
by service class where applicable. Since this
metric excludes unfinished programs, we also
report the \emph{age of the oldest unfinished
program} at the end of the measurement window.

To assess system efficiency, we report the
\emph{number of programs completed} and two
measures of throughput: the rate of completed
steps across all programs and across only
completed programs. We also report the
\emph{KV hit rate}, the fraction of prompt
tokens whose KV is reused from GPU or CPU
memory.

\subsection{Maximum Program Completion Time}
\label{sec:eval-latency}

\begin{figure*}[t]
  \centering
  \includegraphics[width=\textwidth]{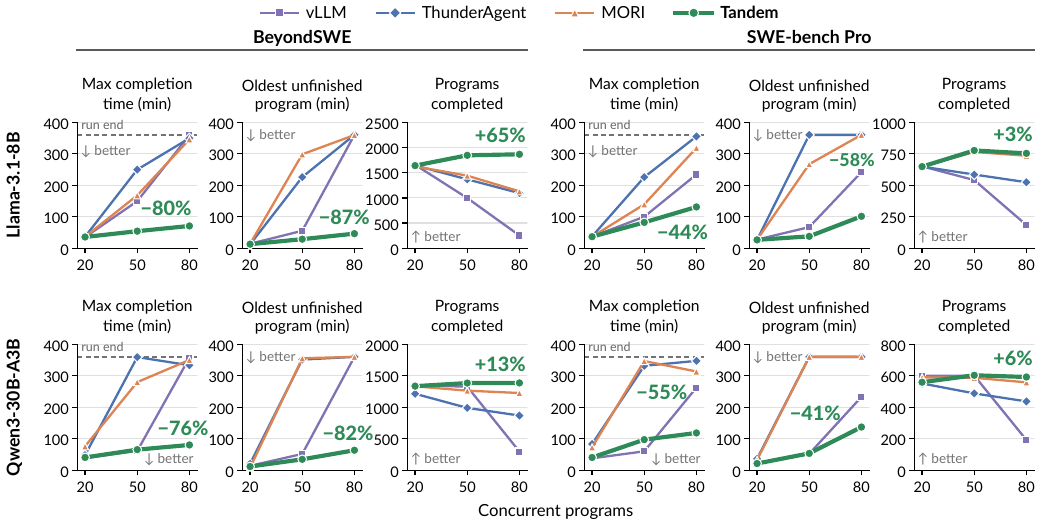}
  \caption{Maximum program completion time, age of the oldest unfinished program at the end of the run and programs completed for Llama-3.1-8B (top) and Qwen3-30B-A3B with 131K context via YaRN (bottom) on BeyondSWE (left) and SWE-bench Pro (right), in 360-minute runs on two H100 GPUs, against the number of concurrent programs $C$. An age of 360 minutes means that a program started at the beginning of the run remains unfinished at its end. Bold percentage in each panel is \sys's change at $C=80$ relative to the best baseline on that metric.}
  \label{fig:eval-tput}
  \label{fig:eval-tput-llama}
  \label{fig:eval-tput-qwen}
\end{figure*}

\begin{table*}[t]
\centering
\footnotesize
\setlength{\tabcolsep}{3pt}
\caption{Throughput of all programs, throughput of completed programs, programs completed and KV hit rate (\S\ref{sec:eval-setup}) in the 360-minute runs on two H100 GPUs. Throughput is in steps per minute. The KV hit rate is averaged over the steps finished in the run. TA is ThunderAgent. All baselines offload KV to a CPU tier (\S\ref{sec:eval-setup}). Ours is \sys. Best per row in bold.}
\label{tab:throughput}
\begin{tabular}{llrrrr@{\hspace{8pt}}rrrr@{\hspace{8pt}}rrrr@{\hspace{8pt}}rrrr}
\toprule
 & & \multicolumn{4}{c}{Throughput} & \multicolumn{4}{c}{Throughput} & \multicolumn{4}{c}{Programs} & \multicolumn{4}{c}{KV hit rate} \\
 & & \multicolumn{4}{c}{of all programs} & \multicolumn{4}{c}{of completed programs} & \multicolumn{4}{c}{completed} & \multicolumn{4}{c}{(\%)} \\
\cmidrule(lr){3-6}\cmidrule(lr){7-10}\cmidrule(lr){11-14}\cmidrule(lr){15-18}
Trace & Conc. & vLLM & TA & MORI & Ours & vLLM & TA & MORI & Ours & vLLM & TA & MORI & Ours & vLLM & TA & MORI & Ours \\
\midrule
\multicolumn{18}{l}{\textit{Llama-3.1-8B}} \\
BeyondSWE & c20 & \textbf{396.5} & 393.5 & 390.6 & 393.4 & \textbf{392.3} & 389.5 & 384.9 & 388.7 & \textbf{1657} & 1643 & 1625 & 1640 & 97.0 & 97.0 & 97.0 & \textbf{97.1} \\
 & c50 & 240.6 & 329.8 & 349.3 & \textbf{445.2} & 227.3 & 318.8 & 339.2 & \textbf{436.2} & 996 & 1367 & 1440 & \textbf{1844} & 90.8 & 94.6 & 94.4 & \textbf{97.1} \\
 & c80 & 60.0 & 270.7 & 278.5 & \textbf{446.4} & 40.7 & 244.1 & 256.3 & \textbf{438.3} & 253 & 1094 & 1129 & \textbf{1864} & 31.1 & 92.9 & 91.5 & \textbf{97.1} \\
\addlinespace
SWE-bench Pro & c20 & \textbf{142.7} & 142.3 & 142.4 & 142.4 & \textbf{139.8} & 139.5 & 139.7 & 139.4 & \textbf{650} & 648 & 649 & 648 & \textbf{96.0} & 95.9 & \textbf{96.0} & \textbf{96.0} \\
 & c50 & 122.5 & 133.5 & \textbf{172.5} & 172.1 & 116.5 & 125.7 & 164.0 & \textbf{166.8} & 541 & 585 & 764 & \textbf{776} & 87.2 & 89.1 & 95.6 & \textbf{96.0} \\
 & c80 & 48.2 & 126.6 & 171.5 & \textbf{172.3} & 38.4 & 112.0 & 156.1 & \textbf{161.7} & 184 & 524 & 734 & \textbf{753} & 20.2 & 87.5 & 95.2 & \textbf{95.7} \\
\midrule
\multicolumn{18}{l}{\textit{Qwen3-30B-A3B}} \\
BeyondSWE & c20 & \textbf{321.6} & 289.8 & 317.3 & 321.2 & \textbf{316.4} & 284.9 & 314.1 & 315.6 & \textbf{1347} & 1214 & 1332 & 1335 & 96.2 & 95.1 & 95.8 & \textbf{96.3} \\
 & c50 & 315.7 & 246.5 & 308.2 & \textbf{329.9} & 301.9 & 232.8 & 295.7 & \textbf{323.5} & 1327 & 990 & 1263 & \textbf{1384} & 96.1 & 94.3 & 94.8 & \textbf{96.2} \\
 & c80 & 71.3 & 220.3 & 303.0 & \textbf{331.7} & 47.5 & 196.8 & 283.9 & \textbf{326.1} & 297 & 868 & 1226 & \textbf{1386} & 55.0 & 93.2 & 94.3 & \textbf{96.2} \\
\addlinespace
SWE-bench Pro & c20 & \textbf{132.0} & 121.8 & 129.7 & 122.1 & \textbf{129.2} & 118.7 & 127.3 & 120.4 & \textbf{599} & 551 & 590 & 559 & \textbf{95.3} & 92.8 & \textbf{95.3} & \textbf{95.3} \\
 & c50 & \textbf{134.7} & 113.4 & 133.6 & 133.6 & 128.9 & 104.7 & 125.6 & \textbf{129.7} & 601 & 488 & 587 & \textbf{603} & 94.9 & 91.1 & 94.9 & \textbf{95.2} \\
 & c80 & 48.3 & 108.2 & \textbf{133.5} & 131.5 & 40.0 & 92.5 & 119.1 & \textbf{127.0} & 192 & 437 & 558 & \textbf{592} & 40.1 & 89.6 & 94.8 & \textbf{95.2} \\
\bottomrule
\end{tabular}
\end{table*}

Figure~\ref{fig:eval-tput} (first plot for a model-trace pair) shows the maximum program completion time of each system. 
At C = 80, \sys achieves a 1.8--4.9$\times$ lower maximum program 
completion time than the best of all three baselines, across both models and 
both traces. Its slowest program finishes in 70.8--131.1 minutes, compared to 
234.2--358.9 minutes for the baselines. The gap remains when we also count programs 
that have not finished (Figure~\ref{fig:eval-tput}, second plot). At $C=80$, the 
oldest unfinished program under \sys is 1.7--7.7$\times$ younger than under the 
best baseline (46.4--137.1 minutes, compared to 232.7--360 minutes). Under ThunderAgent and MORI, programs
that start in the first minute remain
unfinished at the end of the six-hour run. However, under \sys, no completed program's completion
time or unfinished program's age exceeds
138 minutes within the measurement window.

We observe that each baseline delays some programs repeatedly. MORI resumes paused 
programs in order of idleness, but only when a program's whole context fits in an 
instance's free GPU memory. In addition, when a demoted program can not be accommodated 
in the CPU, it discards the program's entire KV. As contexts grow, programs with 
the longest contexts lose 
their KV and are passed over for smaller ones. A 
single step of such a program waits for 326--352 minutes at C = 80 (counting the 
15 minutes after the run in which running programs may finish). Yet MORI keeps a 
KV hit rate of 92--95\% at C = 80 (Table~\ref{tab:throughput}), so high KV reuse alone does not keep 
the slowest program fast.

The picture is more mixed at lower concurrency. At C = 50, \sys achieves a 
1.2--5.5$\times$ lower maximum program completion time than every baseline, except vLLM 
with Qwen3-30B-A3B. In that case, vLLM's slowest program finishes 3.9 minutes 
earlier on BeyondSWE (61.5 vs. 65.4 minutes) and 37.1 minutes earlier on SWE-bench 
Pro (60.1 vs. 97.2 minutes). In the same two settings, \sys's oldest unfinished 
program is the youngest on BeyondSWE (34.6 minutes) and 1.3 minutes older than 
vLLM's on SWE-bench Pro (53.6 vs.\ 52.3 minutes). At $C=20$, every system finishes 
its slowest program in 35--38 minutes. 
The exceptions are MORI and ThunderAgent with Qwen3-30B-A3B. MORI's slowest program 
takes 76.1 minutes on BeyondSWE and 72.5 minutes on SWE-bench Pro, and 
ThunderAgent's takes 48.1 and 83.2 minutes, because these programs spend 22--65 
minutes paused at the router waiting to resume. \sys finishes its slowest program 
within 2.8 minutes of the fastest system in every setting. With Qwen3-30B-A3B, 
its slowest program waits 4--6 minutes in total, mostly before its first step, 
while the admission gate holds it.

The reason vLLM does well with Qwen3-30B-A3B on SWE-bench Pro is that this 
setting combines scarce GPU memory with long tool calls. The weights of Qwen3-30B-A3B 
take up most of the GPU memory, and on SWE-bench Pro, programs spend over 40\% of their time 
in tool calls. As a result, much of the KV belongs to acting programs. \sys keeps 
GPU memory for this KV and holds back requests that would not fit. MORI also 
counts this KV, but it offloads the KV of the most idle programs to its CPU tier 
to make room. vLLM, on the other hand, runs every request that fits in free GPU 
memory. It evicts the KV of acting programs to its CPU tier and loads it back 
when these programs send their next request. vLLM therefore keeps more requests 
running, and its reloads stay cheap as long as its CPU tier can hold the KV of 
all active programs. This is still the case at $C=50$, where its KV hit rate is 
94.9\%. BeyondSWE does not show this effect because its programs spend only 
15--20\% of their time in tool calls, so keeping GPU memory for acting programs 
costs little. The same mechanism explains the completion time gap at $C=50$. 
\sys's slowest program on SWE-bench Pro spends 81.4 of its 97.2 minutes held at 
the router, 29.8 minutes of which is before its first request is admitted, 
while vLLM's slowest program is never held but spends 46.4 of its 60.1 minutes 
in prefill and decode.

\subsection{Differentiated Service}
\label{sec:eval-differentiated-service}

\begin{figure}[t]
  \centering
  \includegraphics[width=0.65\columnwidth]{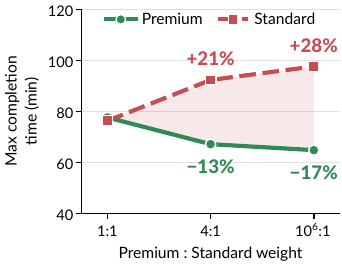}
  \caption{Differentiated service: maximum completion time of Premium and Standard
    programs under \sys as the Premium:\allowbreak Standard weight grows from 1:1 to $10^6{:}1$
    (Llama-3.1-8B on SWE-bench Pro at $C=80$ on two H100 GPUs, 40\% Premium,
    180-minute runs). Percentages: change from 1:1.}
  \label{fig:ablation-weights}
\end{figure}

\sys's ordering rule acts on single requests and does not know a
program's future steps. We now show that it still yields program-level
differentiated service. We run Llama-3.1-8B on SWE-bench Pro at $C=80$
for 180 minutes with 40\% of the programs marked Premium and
Premium:\allowbreak Standard weights of 1:1, 4:1 and $10^6{:}1$, which approximates
strict priority. Figure~\ref{fig:ablation-weights} shows the trade-off.
At 1:1, the slowest Premium and Standard programs finish at about the
same time (77.6 and 76.3 minutes). At 4:1, the slowest Premium program
finishes 13\% sooner (67.2 minutes) and the slowest Standard program
21\% later (92.3 minutes), so the slowest program of either class finishes 19\% later (77.6 to 92.3 minutes). Near-strict priority widens the gap only slightly (64.8 and 97.6
minutes). The weights also shorten the wait of unfinished Premium
programs. At the end of the run, the oldest unfinished Premium program
is 34.1 minutes old at 4:1, compared to 93.5 at 1:1, while the oldest
unfinished Standard program ages only slightly (83.6 vs.\ 79.1 minutes).
A weight of 4:1 achieves 81\% of the reduction in
Premium maximum completion time obtained with near-strict
priority, at a smaller cost to Standard programs. We
therefore use 4:1 weights in our ablation study
(\S\ref{sec:eval-components-ablation}). More generally,
\sys allows providers to trade off maximum completion
times across service classes by setting a single weight.

\subsection{Program Completion and System Efficiency}
\label{sec:eval-throughput}

We now show that \sys does not lower the maximum completion time by
completing fewer programs or wasting capacity. From $C=50$ on, \sys completes the most programs in every setting (Figure~\ref{fig:eval-tput}, third plot of each model-trace pair). At $C=80$, it completes 3--65\% more programs than MORI, 36--70\% more than ThunderAgent and 3.1--7.4$\times$ as many as vLLM. From $C=50$ on, it also has the highest throughput of completed programs (Table~\ref{tab:throughput}), 4--71\% above MORI's at $C=80$. At $C=20$, all systems perform within a few percent of each other, except on Qwen3-30B-A3B, where ThunderAgent's throughput of completed programs is 8--10\% below vLLM's and, on SWE-bench Pro, \sys's is 5--7\% below vLLM's and MORI's, for the reason given in \S\ref{sec:eval-latency}.

Compared to MORI, \sys's gain in programs
completed exceeds its gain in the throughput
of all programs (Table~\ref{tab:throughput}).
This metric counts every finished step,
including those of unfinished programs.
By limiting admission and prioritizing
returning programs, \sys directs more of
its resources toward programs that finish within
the measurement window. At
$C=80$, 2--6\% of \sys's steps belong to unfinished programs, compared
to 6--11\% for MORI, 10--15\% for ThunderAgent and 17--33\% for vLLM.
On SWE-bench Pro with Qwen3-30B-A3B at $C=80$, for example, MORI's
throughput of all programs is 1.5\% higher than \sys's, yet \sys
completes 6.1\% more programs. A higher throughput of all programs
therefore does not imply better program-level performance.

\sys also uses the GPUs efficiently as load grows. Its throughput of all programs rises from $C=20$ to $C=50$ in every setting and remains approximately stable from $C=50$ to $C=80$, and its throughput of completed programs is 3--16\% higher at $C=80$ than at $C=20$, whereas ThunderAgent's throughput falls in every setting.
vLLM's throughput collapses at $C=80$, when its CPU tier can no longer
hold the KV of all active programs and its KV hit rate falls to
20--55\%, compared to 95--97\% for \sys (Table~\ref{tab:throughput}).

\sys's lead over MORI is larger on BeyondSWE, 15--71\% more throughput
of completed programs at $C=80$, than on SWE-bench Pro (4--7\%).
BeyondSWE's tool calls are short, so programs differ little in
idleness, and MORI offloads the KV of programs that are about to send
their next request. For steps that follow a tool call shorter than
2~s, 20\% of the reusable context is no longer on the GPU under MORI on
BeyondSWE, compared to 6--7\% under \sys.

\subsection{Ablation Study}
\label{sec:eval-components-ablation}

\begin{table}[t]
  \centering
  \footnotesize
  \setlength{\tabcolsep}{3pt}
  \begin{tabular*}{\columnwidth}{@{\extracolsep{\fill}}lrrrr@{}}
    \toprule
      & \multicolumn{2}{c}{\textbf{Max (min)}} & & \\
    \cmidrule(lr){2-3}
    Policy & Premium & Standard
      & \smash{\begin{tabular}[b]{@{}r@{}}\textbf{Throughput}\\(steps/min)\end{tabular}}
      & \smash{\begin{tabular}[b]{@{}r@{}}\textbf{Programs}\\\textbf{completed}\end{tabular}} \\
    \midrule
    \multicolumn{5}{@{}l}{\emph{GPU only}} \\
    \quad Least loaded & 290.1 & \textbf{270.9} &  89 &  450 \\
    \quad Cache aware  & 341.0 & 324.3 &  94 &  459 \\
    \quad Resv.        & \textbf{200.8} & 336.5 & \textbf{148} & \textbf{683} \\
    \addlinespace
    \multicolumn{5}{@{}l}{\emph{+ Shared CPU pool}} \\
    \quad Least loaded & 272.7 & 292.2 & 286 & 1272 \\
    \quad Cache aware  & 260.0 & \textbf{235.5} & 290 & 1293 \\
    \quad Resv.        & \textbf{98.6} & 281.8 & \textbf{318} & \textbf{1386} \\
    \addlinespace
    \multicolumn{5}{@{}l}{\emph{+ Admission gate}} \\
    \quad Least loaded & 213.7 & 204.6 & 124 &  567 \\
    \quad Cache aware  & 221.8 & 234.0 & 135 &  607 \\
    \quad Resv.        & \textbf{210.9} & \textbf{191.6} & \textbf{175} & \textbf{781} \\
    \addlinespace
    \multicolumn{5}{@{}l}{\emph{+ Cancel-On-Safe}} \\
    \quad Least loaded & 276.0 & \textbf{289.7} & 138 &  656 \\
    \quad Cache aware  & 279.7 & 350.5 & 134 &  631 \\
    \quad Resv.        & \textbf{241.6} & 335.5 & \textbf{158} & \textbf{732} \\
    \bottomrule
  \end{tabular*}
  \caption{Effect of individual mechanisms under different
routing and scheduling policies. Each experiment runs
Llama-3.1-8B on BeyondSWE at $C=80$ for 360 minutes on
four A100 GPUs. Each block independently adds one mechanism
to the GPU-only configuration. Resv.: \sys's coordinated
routing and scheduling policies with 4:1 service-class
weights. Least loaded: ThunderAgent's router.
Cache aware: a cache-aware router.
The latter two use FIFO instance scheduling without
differentiated service; their programs are grouped into
Premium and Standard for comparison.
Max: maximum completion time over completed programs.
Throughput: completed-program steps per minute.
Bold: best value within each block.}
  \label{tab:ablation-router}
\end{table}

\paragraph{Contribution of each component.}
We run Llama-3.1-8B on BeyondSWE at $C=80$ for 360
minutes on four A100 GPUs, giving the router more
placement choices. We compare \sys's coordinated
routing and scheduling policies with ThunderAgent's
least-loaded router (\emph{Least loaded}) and a
cache-aware router (\emph{Cache aware}), both using
FIFO instance scheduling without differentiated service.
For each policy, we start with GPU memory only and
enable the shared pool, admission gate and Cancel-On-Safe
one at a time to isolate their individual effects.
Table~\ref{tab:ablation-router} shows that \sys achieves
the lowest Premium maximum completion time and completes
the most programs in every configuration, although
preferential service can increase the Standard maximum.

\paragraph{The shared pool reduces the cost
of pauses and migrations.}
Without the pool, a program may need to
recompute its context after losing its
GPU-resident KV. Adding the pool to \sys's
routing and scheduling policies increases
the KV hit rate from 86\% to 97\% and reduces
maximum completion time by 51\% for Premium
programs (200.8 to 98.6 minutes) and 16\%
for Standard programs (336.5 to 281.8
minutes). The pool reduces the work required
to serve programs, while weighted scheduling
determines which requests receive
preferential service.

Sharing KV also reduces the cost of resuming
programs on instances that do not hold their
prefixes. Consequently, the advantage of
\sys's routing and scheduling policies in
programs completed narrows from 49--52\%
without the pool to 7--9\% with it. In the
admission-gate and Cancel-On-Safe
configurations, which do not include the
pool, GPU memory again limits KV reuse, and
the advantage returns to 29--38\% and
12--16\%, respectively.
Nevertheless, \sys completes twice as many
programs when the pool is enabled
(683 to 1386).

\paragraph{Limiting admission helps programs finish sooner.}
Adding the admission gate reduces maximum completion
time under \sys's routing and scheduling policies by
37\% (336.5 to 210.9 minutes), while completing 14\%
more programs (683 to 781). By limiting competition
from new programs, the gate reduces contention at
individual instances and can give the router more
placement choices when resuming programs. We observe
that the slowest programs spend more time executing
on the GPUs than waiting at the router.

With the gate, the three policies achieve similar
Premium maxima (210.9--221.8 minutes), dominated by
a single decode-heavy program. However, \sys reduces
the 99th-percentile Premium completion time to 120.9
minutes, compared to 162.0 and 138.0 minutes under
Least loaded and Cache aware, respectively.

\paragraph{Cancel-On-Safe complements
cache-aware scheduling.}
Cancel-On-Safe cancels 91\% of pause marks
and reduces pauses per program by a factor
of 3.5--4.3 under all three policies.
Avoiding a pause reduces opportunities for
KV loss, but \sys's ordering rule already
favors resuming programs with reusable
GPU-resident KV. Consequently, Cancel-On-Safe
reduces recomputed prompt tokens by 15\%
and 14\% under Least loaded and Cache aware,
but only 4\% under \sys. The corresponding
increases in programs completed are 46\%,
37\% and 7\%, respectively. Despite reducing
pauses and recomputation, Cancel-On-Safe
alone does not consistently reduce overall
maximum completion time.

\paragraph{Cache-aware placement alone is
insufficient.}
When only GPU memory is available, both
where and when a program resumes determine
whether its KV can be reused. In this
setting, \sys's coordinated routing and
scheduling policies recompute 21--22\%
fewer prompt tokens and complete 49--52\%
more programs than Least loaded and
Cache aware. In contrast, the number of
programs completed under the latter two
policies differs by less than 9\% across
all configurations. These results suggest
that accounting for KV availability when
placing programs is insufficient without
also considering their scheduling order.

\paragraph{Differentiated service under
different memory configurations.}
\sys achieves the lowest Premium maximum
completion time in all four configurations.
Moreover, at the end of each run, none of
its unfinished Premium programs is older
than 120 minutes, whereas Least loaded and
Cache aware leave up to 10 and 8 such
programs, respectively.

The improvement for Premium programs can
come at the expense of Standard programs.
With the shared pool, \sys reduces the
Premium maximum to 98.6 minutes, compared
to 260 minutes under Cache aware, but
increases the Standard maximum from 235.5
to 281.8 minutes. Nevertheless, preferential
service need not reduce the number of
Standard programs completed. With GPU
memory only, \sys completes 396 Standard
programs, compared to 272 and 277 under
Least loaded and Cache aware, respectively.

\paragraph{Overheads.}
\label{sec:eval-overheads}
\sys's mechanisms cost little at runtime, and its pool writes less KV
to CPU memory than the baselines' tiers. It writes a block only when
the block is about to leave the GPU, is not yet in the pool and is
still referenced by an unfinished program, and it stores a shared
prefix only once. Over the 360-minute runs at $C=80$ on the H100 GPUs, \sys writes 7.1--13.0~TiB of KV to CPU memory, which is 1.1--5.5$\times$ less than MORI, 1.9--3.1$\times$ less than ThunderAgent and 4.7--6.8$\times$ less than vLLM. Reordering an instance's queue takes 1.2~ms on average on the H100 GPUs and 2.1~ms on the A100 GPUs, and at most 25~ms, mostly to find each request's uncached prompt length. In runs with at least 50 concurrent programs, 80--93\% of a migrating program's blocks have already left its original GPU, so the router holds the program's request for only 58~ms on average on the H100 GPUs and 359~ms on the A100 GPUs. Only one of the 32,369 migrations reached the 10~s timeout, after which the router forwarded the request anyway and the program completed eventually.

\section{Related Work}
\label{sec:related}

\paragraph{Program-aware scheduling.}
Parrot~\cite{parrot} exposes the structure of LLM applications to the
serving system, Agentix~\cite{autellix} schedules each LLM call by the
service its program has already received, and vLLM
Router~\cite{vllmrouter} keeps each session on one replica.
ThunderAgent~\cite{thunderagent}, on which \sys builds, pauses and
resumes whole programs, and MORI~\cite{mori} also offloads the KV of
the most idle programs to a per-instance write-back CPU tier. These
systems decide when and where a program runs, but their routers do not
anticipate how instances order requests. \sys coordinates routing and
instance scheduling through one ordering rule and Prefill Reservations,
supports service classes without strict priority, and uses program
state to manage KV.

\paragraph{Cache-aware routing.}
SGLang~\cite{sglang}, Preble~\cite{preble}, Dynamo~\cite{dynamo},
llm-d~\cite{llmd} and CacheRoute~\cite{cacheroute} send a request to a
replica that holds a long prefix of its prompt, traded off against the
replica's load. They estimate load from the work queued at a replica,
which mispredicts a request's wait once replicas reorder their queues
(\S\ref{sec:design:sched}). \sys's router anticipates each instance's
scheduling order to estimate the uncached
work that may delay an incoming request.

\paragraph{KV retention and sharing.}
InferCept~\cite{infercept}, Continuum~\cite{continuum} and
UNISON~\cite{unison} decide whether to keep a program's KV across a
tool call by predicting when the program will return. Rather than predicting when programs will
return, \sys uses program state to guide
KV retention and eviction. KVTether~\cite{tetherkv} also manages
KV by lifecycle across memory tiers, but it requires each agent harness
to report context changes and leaves scheduling to the serving stack,
whereas \sys infers lifecycle in the router without modifying the agent.
Mooncake~\cite{mooncake}, LMCache~\cite{lmcache} and llm-d~\cite{llmd}
share KV across engines, and Llumnix~\cite{llumnix} live-migrates
running requests with their KV. Neither write-back caching nor sharing
KV across instances is new on its own. \sys's contribution is a shared
write-back pool driven by the program state that also pauses, resumes
and migrates programs, coordinated with a router that decides where
each program resumes.

\section{Conclusion}
\label{sec:conclusion}
Serving agents requires keeping the completion time of every
program low, not simply reducing GPU work. Our study shows
that even systems with high KV reuse can repeatedly delay
some programs. Whether a program reuses its KV depends on
when its requests run, where it resumes after a pause, and
which KV the system retains. These decisions affect one
another and must therefore be made together.

\sys coordinates these decisions through a common ordering
rule and the program state maintained at the router. The
ordering rule balances KV reuse with differentiated service
and lets the router anticipate instance scheduling decisions.
The admission gate and Cancel-On-Safe avoid unnecessary
interruptions to programs, while a shared write-back CPU
pool preserves reusable KV across instances. Across two
coding-agent traces and two LLMs, at 80 concurrent programs,
\sys reduces maximum program completion time and the age
of the oldest unfinished program by factors of 1.8--4.9
and 1.7--7.7, respectively, while completing 3--65\%
more programs than the best baseline for each metric.

\ifanonymous\else
\section{Acknowledgments}
We thank Shashwat Gupta for helping us rediscover weighted shortest processing time scheduling policy in this context. He worked on a version of this problem while interning at Microsoft.

\fi

\bibliographystyle{plain}
\bibliography{references}

\end{document}